%% file: MAIN-TEXT.tex
\pdfoutput=1
\documentclass[sigconf,nonacm]{acmart}
\AtBeginDocument{%
  }

\setcopyright{acmlicensed}
\copyrightyear{2018}
\acmYear{2018}
\acmDOI{XXXXXXX.XXXXXXX}
\acmConference[Conference acronym 'XX]{Make sure to enter the correct
  conference title from your rights confirmation email}{June 03--05,
  2018}{Woodstock, NY}
\acmISBN{978-1-4503-XXXX-X/2018/06}

\ExplSyntaxOn
\NewDocumentCommand{\iquote}{m}
  { \iquote_render:nn {#1} {} }
\cs_new_protected:Npn \iquote_render:nn #1#2
  {
    \peek_meaning_remove:NTF \c_space_token
      { \iquote_render:nn {#1} {#2~} }
      {
        \peek_meaning:NTF \pid
          { \begin{quote}\color{teal}\itshape #1 }
          { \textcolor{teal}{\textit{#1}} #2 }
      }
  }
\ExplSyntaxOff
\newcommand{\pid}[1]{\par\hfill\textnormal{---~#1}\end{quote}}
\NewDocumentCommand{\pquote}{m}{{\color{teal}\ttfamily\spaceskip=0.45em plus 0.25em minus 0.1em\relax #1}}

\begin{document}

\title{Reconfiguring Scientific Work with AI Agents: A Team Case Study}

\author{Lev Tankelevitch}
\email{levt@microsoft.com}
\orcid{0000-0003-1286-5194}
\affiliation{%
  \institution{Microsoft Research}
  \city{Cambridge}
  \country{UK}
}

\correspondingauthor

\author{Si\^an Lindley}
\email{sian.lindley@microsoft.com}
\orcid{0000-0001-6841-614X}
\affiliation{%
  \institution{Microsoft Research}
  \city{Cambridge}
  \country{UK}
}

\renewcommand{\shortauthors}{Tankelevitch and Lindley}

\input{0-abstract}


\begin{teaserfigure}
  \centering
 \includegraphics[width=0.8\textwidth]{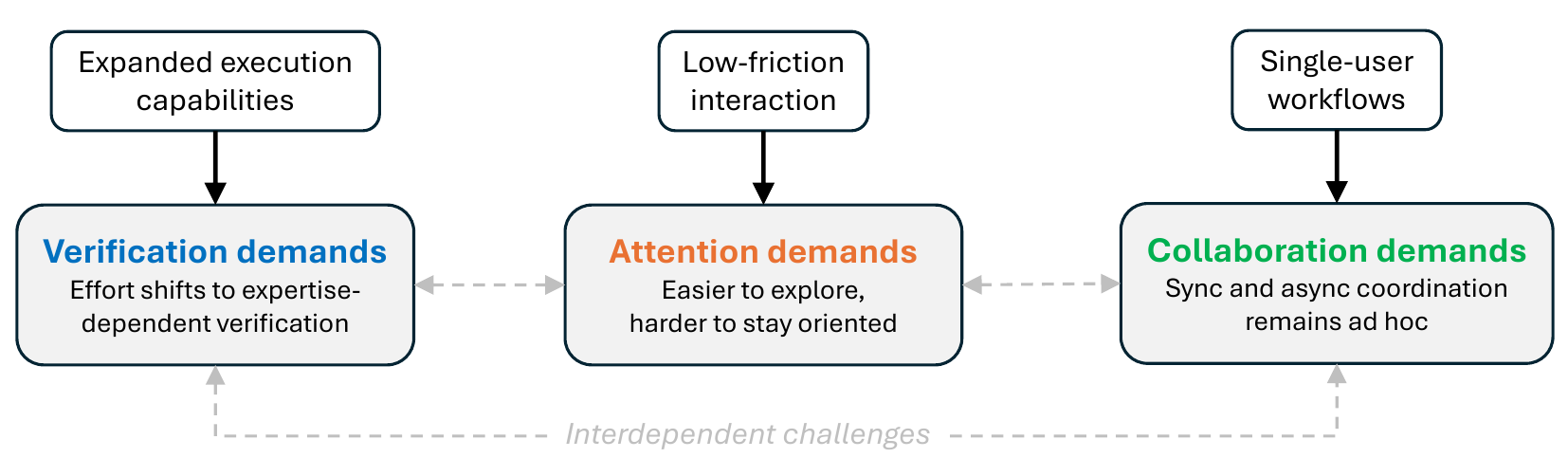}
  \caption{AI agents reconfigured rather than automated away the team's scientific work. Expanded execution capabilities shifted effort toward verification that depended on expertise; low-friction interaction made it easier to explore but harder to stay oriented; and single-user workflows left synchronous and asynchronous coordination ad hoc. These demands reinforce one another and must be addressed together.}
  \Description{A diagram with three columns. At the top of each column, a white box names a property of agentic workflows: ``Expanded execution capabilities,'' ``Low-friction interaction,'' and ``Single-user workflows.'' A solid arrow points down from each to a grey box naming a resulting demand on people: ``Verification demands: effort shifts to expertise-dependent verification'' in blue; ``Attention demands: easier to explore, harder to stay oriented'' in orange; and ``Collaboration demands: sync and async coordination remains ad hoc'' in green. Dashed grey double-headed arrows connect adjacent demand boxes, and a dashed line labeled ``Interdependent challenges'' runs beneath and links the first and third boxes, indicating that all three demands are interconnected.}
  \label{fig:teaser}
\end{teaserfigure}

\maketitle

\input{1-introduction}
\input{2-relatedwork}
\input{3-methods}

\input{4-findings}
\input{5-discussion}
\input{6-conclusion}

\begin{acks}
We thank all the participants in our study for their time and insights, as well as our colleagues at Microsoft Research Cambridge for their valuable feedback and support.
\end{acks}

\bibliographystyle{ACM-Reference-Format}
\bibliography{references}

\end{document}

%% file: 0-abstract.tex
\begin{abstract}
  Scientific work increasingly incorporates AI agents acting directly on project files, code, and domain tools, yet little is known about how research teams integrate them into collaborative practice. We present a qualitative case study of an interdisciplinary empirical science team adopting AI agents across its workflows, combining interviews, observed collaborative working sessions, and human-AI conversation logs. Living specifications and a shared context repository grounded agents in evolving intent and local knowledge across planning, analysis, interpretation, and writing---reducing fragmentation, enabling domain scientists to execute computational analyses previously requiring specialists, and shifting the computational specialist's effort toward evaluation. Yet agents reconfigured rather than automated away human work: these new capabilities created verification demands at expertise boundaries, low-friction branching interaction required active attention and orientation, and while collaborative sessions aligned the team, shared context did not sustain collective awareness or cross-disciplinary handoffs. We outline design implications for making agent-assisted team science valid, manageable, and collaborative.
\end{abstract}

%% file: 1-introduction.tex
\section{Introduction}

Generative AI is becoming embedded in scientific workflows, concentrated especially in data analysis, quantitative modelling, and writing, alongside growing use of coding and workflow-integrated agents that connect previously fragmented tools and data~\cite{codreanu2026science,hermle2026discovery}. By operating directly on project files, executing code, and running analyses, such agents enable domain scientists to pursue questions that previously required specialist implementation. Yet large-scale surveys also indicate that easier execution shifts rather than eliminates bottlenecks: verifying AI outputs and validating findings downstream absorb substantial effort---especially in the life sciences---and realizing gains depends on how research teams reorganize work around new tools~\cite{codreanu2026science,hermle2026discovery}. Producing an analysis is not the same as establishing a defensible scientific result: because scientific inquiry is inherently collaborative, an analysis only becomes valuable when it addresses shared research questions, respects local data and methodological constraints, and can be evaluated and integrated across collaborators with distributed expertise. Alongside aggregate studies of adoption \cite{codreanu2026science,hermle2026discovery,obrien2026survey} and efforts to automate scientific tasks \cite{gottweis2026coscientist, bragg2026astabench}, a distinct empirical question therefore concerns how teams incorporate agentic capabilities into ongoing practice---the human judgment, attention, and collaboration through which those capabilities become scientifically useful.

Prior research documents scientists' practical verification strategies~\cite{obrien2025scientists,obrien2026validation}, iterative refinement of objectives through sustained agent use~\cite{bauerle2026intentmaking}, and early workflow automation within scientific organizations~\cite{wagman2025science}. Fieldwork further shows that meaningful oversight depends on expertise, visibility, and control rather than simply placing a person in the loop~\cite{passi2026oversight}. Less is understood about how adopting agents changes a team's ongoing, interdependent scientific practice. As agents connect activities and enable scientists to pursue analyses more directly, how do teams of scientists preserve intent, evaluate analytical choices, maintain orientation across evolving work, and coordinate expertise? Addressing these questions requires examining how individual interactions, shared artifacts, and collaborative practices develop together over time.

We examine these questions through a qualitative case study of an interdisciplinary empirical science team in a large technology organization. Between March and June 2026, we collected interviews with four team members, recordings of collaborative working sessions, and human-AI conversation logs. The broader team---whose expertise was distributed across domain science, machine learning, hardware engineering, and analytical methods---adopted custom agents, living study specifications, and a shared repository of local domain knowledge to enable AI-assisted study planning, analysis, interpretation, and writing.

Our findings trace how specifications and shared context reduced repeated reconstruction of scientific intent and local knowledge. Domain scientists could drive analyses more directly, while the computational scientist redirected effort toward testing and comparison. These gains did not remove dependence on expertise: verification drew on domain judgment, independent tests, and colleagues' analyses. Low-friction interaction also required scientists to manage branching work and scrutinize successive choices. Collaborative agent sessions helped participants negotiate terminology and study direction, while access to shared context did not provide continuing awareness of colleagues' work, and cross-disciplinary handoffs still depended on human orchestration. In summary, we contribute:

\begin{itemize}
    \item \textbf{An empirical account} of an interdisciplinary scientific team's adoption of agents across interconnected scientific activities, tracing evolving practices through interviews, collaborative working sessions, and interaction records.
    \item \textbf{A case-grounded analysis} of how workflow integration and expanded capability reshape verification, attention, and collaboration (Figure~\ref{fig:teaser}). This distinguishes implementation independence from evaluative independence, low-friction interaction from sustained orientation, and shared context from collective awareness.
    \item \textbf{Design implications} for making agent-assisted scientific work \emph{valid, manageable, and collaborative}, including preserving inspectable intent and evidence, supporting orientation across evolving work, and helping teams recognize when and how to involve relevant expertise.
\end{itemize}

%% file: 2-relatedwork.tex
\section{Related Work}

We situate our study in research on AI use in scientific workflows, the work of steering and evaluating agentic analyses, and coordination across expertise. Throughout, we distinguish empirical accounts of researchers' practices from systems contributions that propose and evaluate particular forms of support.

\subsection{AI Use in Scientific Workflows}

Empirical studies show researchers incorporating generative AI across scientific activities, while revealing different aspects of this adoption. Wagman et al.'s survey and interviews in a scientific organization throughout 2024 document both enacted and envisioned uses spanning scientific and operational work, alongside concerns about reliability, sources, and institutional risk~\cite{wagman2025science}. More recently, large-scale usage and survey reports from Google~\cite{codreanu2026science} and Anthropic~\cite{hermle2026discovery} offer a macro-level view of adoption across disciplines. Both find heavy concentration in data analysis---accounting for nearly half of coding-agent sessions in Anthropic's report~\cite{hermle2026discovery}---and writing, alongside early moves toward workflow-integrated tools and LLM-orchestrated pipelines that connect fragmented resources~\cite{codreanu2026science,hermle2026discovery}. Crucially, both indicate that easier execution shifts rather than removes bottlenecks: Google's report documents downstream shifts toward validation, growing backlogs of untested hypotheses, and substantial auditing overhead~\cite{codreanu2026science}, while Anthropic's highlights verification capacity, question selection, physical work, and organizational restructuring as continuing limits~\cite{hermle2026discovery}. These high-level reports motivate examining the local mechanisms---around shared context, cross-expert evaluation, orientation, and collaboration---through which teams make agentic workflows scientifically usable.

Closer examinations of scientific programming show how adoption, perceived productivity, and verification trade off in practice. O'Brien and colleagues have explored key aspects of this across multiple studies~\cite{obrien2025scientists,obrien2026survey,obrien2026landmarks,obrien2026validation}. A mixed-methods study documents how scientists use LLMs to work with unfamiliar languages and libraries, alongside varied and sometimes brittle verification strategies~\cite{obrien2025scientists}. In a larger cross-institutional survey of scientific programmers, O'Brien et al.\ find adoption highest among less experienced programmers---predominantly through general-purpose chat tools---and show that lower experience, fewer formal development practices (such as testing and code review), and accepting longer blocks of generated code predict higher perceived productivity, suggesting that scientists may gauge productivity by generation speed rather than validation~\cite{obrien2026survey}. Such evidence helps explain who adopts these tools, what they delegate, and how perceived gains can diverge from oversight, but leaves open how agentic interactions connect across a team's workflows, and how individual practices develop alongside shared artifacts and distributed expertise.

\subsection{Steering and Evaluating Evolving Analyses}

Steering AI-assisted analyses is rarely a matter of specifying fixed requirements up front~\cite{drosos2024rubberduck,tankelevitch2024metacognitive}. In a formative study with expert mathematicians, B{\"a}uerle et al.\ characterize human--AI discovery as intertwined cycles of \emph{intentmaking}---refining what experiment to pursue---and \emph{sensemaking}, interpreting generated results, noting that cheap exploration also invites specification drift~\cite{bauerle2026intentmaking}. Recent HCI systems respond to this challenge by making analytical intent explicit and revisable---through editable co-execution plans~\cite{kazemitabaar2024steering,feng2026cocoa}, prompt-time checking against shared rules~\cite{feng2026intentlint}, and conflict-aware updates to persistent specifications~\cite{vaithilingam2025semantic}. While bounded evaluations show promise for steerability and misalignment detection, they leave open how evolving commitments are negotiated and sustained in empirical research where validation is less readily formalized.

Even when intent is explicit and code runs without error, empirical work shows why execution does not establish validity~\cite{gu2024analysts,dhanorkar2026oversight}. O'Brien's log-based study finds that scientists' reliance on visual inspection and circular LLM explanations can miss silent changes to analytical parameters or logic~\cite{obrien2025scientists}. In a companion analysis of recalled episodes from O'Brien et al.'s survey, reported checks are overwhelmingly informal and individual---rarely involving automated tests or peer review---and evaluation confidence correlates with confidence in oneself and the tool rather than the checks reported, underscoring a distinction between task-appropriate independent evidence and evaluation confined to a closed human--AI loop~\cite{obrien2026validation}. Although these self-reports capture recalled practices rather than observed correctness, fieldwork in a computational biology laboratory by Passi and Singh similarly demonstrates how numerically plausible outputs can conceal methodologically invalid procedures, arguing that meaningful oversight requires knowledge, observation, control, and the capacity to intervene~\cite{passi2026oversight}. Emerging provenance interfaces such as Veriscope aim to make conversational claims easier to trace back to data, code, and visuals~\cite{meng2026veriscope}, yet navigable links do not by themselves establish whether the underlying methodology is scientifically justified.

As coding agents multiply code and analytical branches beyond what one researcher can inspect, keeping evolving work legible introduces a further burden. In an ongoing contextual inquiry, O'Brien observes scientists inventing personal ``landmarking'' conventions---such as lab-notebook commits, minimal merged diffs, or reviewed specification files---to distinguish human-reviewed rationale from agent-only context~\cite{obrien2026landmarks}. These preliminary cases foreground orientation and review status while leaving collaborative consequences untested. Our study brings these three threads together within an interdisciplinary team's ongoing practice: how scientists preserve evolving intent, maintain orientation across expanding exploration, and draw on distributed expertise to evaluate analyses---distinguishing gaining the ability to implement an analysis from gaining the ability to judge it independently.

\subsection{Shared Artifacts and Coordination Across Expertise}

Existing empirical studies of AI in scientific work predominantly examine individual interactions or lab- and organization-level oversight, leaving day-to-day team coordination largely unexamined---noted mainly by its absence in validation~\cite{obrien2026validation}, framed at an organizational or laboratory level~\cite{wagman2025science,hermle2026discovery,passi2026oversight}, or raised as a prospective concern~\cite{obrien2026landmarks}. Yet science is routinely collaborative, and research in CSCW and team cognition establishes that coordinating interdependent work across expertise is an active, continuing accomplishment. Distributed collaboration depends on articulation work---managing dependencies and adapting plans in situated practice~\cite{schmidt1992taking,suchman1987plans}---and on building and repairing common ground through interaction~\cite{clark1991grounding}. Shared repositories function as common information spaces only when continually interpreted and negotiated across local practices rather than treated as self-explanatory records~\cite{bannon1997constructing,star1989institutional,lee2007boundary}. Across disciplines, coordination relies less on uniform knowledge overlap than on knowing who holds which expertise and when to draw on it~\cite{wegner1987transactive,cannonbowers1993shared}, supported by selective awareness of others' work that balances the costs of sharing and attending~\cite{dourish1992awareness}. Empirical work on multidisciplinary AI teams reflects these dynamics: Piorkowski et al.'s case study documents recurring communication gaps around knowledge, trust, and expectations that require continuing translation across roles, not merely access to common documents~\cite{piorkowski2021communication}. 

Agentic AI places new strain on these coordination mechanisms. Conversational models tend to presume common ground rather than initiate grounding acts~\cite{shaikh2024grounding,shaikh2025rifts,poelitz2026benchmark,poelitz2026referential}, and as agents rapidly generate and revise artifacts across asynchronous workflows, persistent records remain accessible even as their current status---whether an assumption is active, superseded, or verified---drifts. Lindley et al.\ frame this broader challenge for human--AI teams as sustaining \textit{coordination continuity}: keeping shared representations, their evolving coordination status, and targeted interaction mechanisms aligned across consequential moments such as handoff and re-entry~\cite{lindley2026coordination}. Recent HCI work has begun exploring multi-user interaction with AI agents in contexts such as collaborative document editing~\cite{lehmann2026collaborative}. For scientific workflows, Aleena transforms distributed project communications into reviewable records of decisions, risks, and open questions~\cite{dani2026aleena}, whereas Mycelium proposes provenance-aware shared context graphs and asynchronous routing across researchers and agents~\cite{choudhury2026networked}. Together, this work clarifies why shared context alone is fragile and points to mechanisms for preserving it. We examine how adopting agentic infrastructure interacts with a team's collaboration needs and what gaps remain. 

\subsection{Synthesis and Research Questions}

Taken together, empirical studies show that AI eases scientific execution but shifts effort toward validation, that intent evolves and staying oriented takes deliberate effort as agentic work expands, and that checks often remain individual and informal. Yet these accounts largely examine individuals, whereas modern science is collaborative and interdisciplinary, and CSCW research shows that work across expertise depends on shared artifacts and knowing whom to draw on. It remains unclear how workflow integration, evaluation, and coordination develop together within a team's ongoing practice. We therefore ask:

\begin{enumerate}
    \item[\textbf{RQ1:}] How do scientists within a team incorporate agentic AI into ongoing scientific workflows?
    \item[\textbf{RQ2:}] How does agentic assistance reshape the work of conducting and evaluating analyses across different forms of expertise?
    \item[\textbf{RQ3:}] How do scientists maintain orientation and coordinate with collaborators as agent-assisted work unfolds?
\end{enumerate}

%% file: 3-methods.tex
\section{Methods}

To examine how agentic workflows reshaped an interdisciplinary scientific team's work over time, we conducted a qualitative case study combining interviews, observed collaborative working sessions, and human-AI conversation logs.

\subsection{Setting}

The research was conducted with a small, distributed interdisciplinary empirical science team situated between research and product development within a large technology organization. The broader team consisted of 8 people, and brought together domain scientists, computational and statistical specialists, and software and hardware engineers working across a recurring cycle of study planning, data collection, analysis, and scientific writing, often involving external collaborators. Studies regularly introduced new contextual conditions and produced large, multimodal datasets in specialized formats. Over the course of the study (March--June 2026), the team's AI use shifted from ad hoc individual experimentation with general-purpose chat tools and agents to a more structured workflow centered on a custom data agent, domain-specific tools, living study specifications, and a shared repository of local project knowledge.

\subsection{Participants}

From this broader team, we recruited four members whose roles captured key scientific, technical-leadership, and computational perspectives on the team's work and its adoption of AI (Table~\ref{tab:participants}). Three formed the core group working most closely on study planning, execution, and analysis (P1--P3), while the fourth contributed specialist computational expertise (P4). Participants varied in programming and statistical experience, from domain scientists with little or partial coding experience to specialists who developed tools or conducted advanced analyses. We refer to participants using anonymized identifiers (P1--P4) paired with broad role labels.

\begin{table}[t]
    \caption{Participants and data in which they were represented.}
    \label{tab:participants}
    \small
    \begin{tabular}{p{0.08\linewidth} p{0.25\linewidth} p{0.57\linewidth}}
        \toprule
        ID & Role & Data contribution \\
        \midrule
        P1 & Technical lead & Group interviews; observed collaborative work \\
        P2 & Domain scientist & Group interview; one-to-one interview; observed collaborative work; human-AI conversation logs \\
        P3 & Domain scientist & Group interview; two one-to-one interviews; observed collaborative work; human-AI conversation logs \\
        P4 & Computational scientist & One-to-one interview \\
        \bottomrule
    \end{tabular}
\end{table}

\subsection{Data}

The dataset was collected between March and June 2026 and combined elicited accounts with records of work in practice across three data sources:

\begin{enumerate}
    \item \textbf{Interviews.} We conducted two group interviews with members of the team. These established the organizational and technical context, mapped the team's end-to-end workflow, and elicited shared accounts of how AI use was developing. We also conducted four semi-structured one-to-one interviews across three participants. Two took place during the initial discovery period and examined individual working practices and experiences with chat-based AI and agents; two later follow-up interviews examined how practices had developed after participants had used the structured workflow over time.

    \item \textbf{Observed collaborative working sessions.} We collected recordings of five synchronous collaborative working sessions in which members of the core group used the agent while planning and conducting analyses. Researchers observed these sessions without directing the work or asking questions. The recordings therefore captured naturally occurring discussion around prompts, specifications, analytical choices, agent outputs, tool use, and coordination among participants. The sessions were transcribed for analysis, and we also obtained the corresponding human-AI conversation logs from these sessions (included within the corpus described in~(3) below).

    \item \textbf{Human-AI conversation logs.} We obtained the LLM chat sessions of the two domain scientists (P2 and P3) from March to May 2026, spanning both earlier ad hoc chat and agent use and later use of agents within the structured workflow. The 56 sessions contained 864 user prompts (P2: 300; P3: 564), ranging from 1 to 159 prompts per session, and preserved the full sequence of prompts and model responses.
\end{enumerate}

\subsection{Analysis}

We analyzed the data using a human-led, AI-assisted thematic analysis adapted from Braun and Clarke~\cite{braun2006using}, using GitHub Copilot with Claude Opus 4.6 as the primary model and GPT-5.4 for cross-model auditing. Because the dataset combined elicited accounts with records of practice, we analyzed the three data sources separately before synthesizing them.

For the interviews, the primary model first generated an initial coding pass guided by the research questions and interview guides. Each code comprised a descriptive label, a definition, and supporting excerpts, and was tagged with one or more sensitizing lenses (workflow practices, AI interaction, interpersonal dynamics, and frictions or breakdowns); the model then merged overlapping codes and grouped them into descriptive clusters. The lead author reviewed, edited, and re-organized these codes alongside the raw transcripts, re-orienting the coding toward discrete pain points located within the team's work cycle (planning, data collection, analysis, and writing). From this, the lead author drafted candidate themes. The primary model was then used to search the transcripts for further confirming and disconfirming evidence, coding errors, and potentially omitted themes. Independently, a separate GPT-5.4 instance without access to the preceding analysis audited the candidate themes and supporting evidence against the raw transcripts for evidential support, completeness, and structure. The lead author reviewed and edited these outputs against the raw transcripts, iteratively refining the thematic structure while retaining authority over interpretation, theme boundaries, and naming.

We applied the same process to the observed collaborative working sessions and then to the human-AI conversation logs, adding a deductive pass to the conversation logs using themes from the first two corpora. Finally, the lead author reconciled themes and evidence across all three sources into the integrated findings below, relating the benefits of agentic workflows to the verification, attention, and coordination demands they created.

\subsection{Ethics and Anonymization}

Participation in the study was voluntary, and informed consent was obtained from all four participants represented in our dataset and analysis.\footnote{Ethics authorization was provided by Microsoft Research's Institutional Review Board (IORG0008066, IRB00009672).} Because the study examined a small team within a single organization, we took steps to reduce identifiability: we use anonymized identifiers (P1--P4) paired with broad role labels, omit narrower biographical, organizational, and project details, and replace identifying names of internal tools, repositories, projects, and team members with descriptive terms in brackets. Quotations were lightly edited for readability without altering their meaning.

%% file: 4-findings.tex
\section{Findings}

Our findings trace how agentic infrastructure reconfigured the team's scientific work across four themes. First, we show how living specifications, shared context, and file-based workspaces reduced fragmentation across stages and tools. We then examine three demands that accompanied this shift: new verification work as broadened execution met expertise boundaries, new attention and orientation demands from low-friction agent interaction, and persistent human coordination work required to sustain awareness and cross-disciplinary handoffs, even when collaborative working sessions helped align the team.

\subsection{From Fragmented to Integrated Scientific Work}

Because the team's scientific work was dispersed across documents, tools, and people, ongoing projects and early AI use required repeated context reconstruction. The team built agentic infrastructure to counter this fragmentation, externalizing two forms of context: evolving study intent, articulated through question loops and living specifications, and local domain knowledge, assembled in a shared context repository. Operating on these artifacts within file-based workspaces let agents connect analysis, interpretation, literature, and writing directly on persistent project files---reducing cold starts across sessions and tools, even as integration remained bounded.

\subsubsection{Fragmentation required repeated context reconstruction}

Fragmentation of the team's work pre-dated AI. It reflected both the genuine variety of the team's work and longstanding difficulty maintaining continuity across projects. The team had, in the technical lead's words, \iquote{``tried everything''}: Kanban boards, project-management systems, KPIs, and other task trackers, without any one approach stabilizing as a coherent account of the team's work. Project knowledge was equally spread across PowerPoints, notes, and other documents.

Early AI use reproduced this fragmentation. Participants consulted general-purpose AI assistants in separate chat windows, then manually transferred responses into documents, without pointing assistants to the relevant context. Describing how they drafted documents, P2 reflected:

\iquote{``I don't say, hey, [LLM tool], here's the document that I'm actually writing\ldots{} I don't give it access to this. Perhaps I'm just kind of copying and pasting.''}\pid{P2, domain scientist}

Assistants therefore lacked access to the evolving work product, and the document retained outputs without necessarily preserving the reasoning behind decisions. Each new interaction required participants to restate relevant goals, terminology, data formats, and prior choices.

Knowledge was similarly fragmented across people. Team members described themselves as working in silos, with device knowledge, analytical expertise, and project history concentrated in different individuals. Specialists were brought into projects intermittently. P3 described involving the computational scientist in a statistical analysis as happening \iquote{``on a piecemeal basis''}, so the team had to reconstruct the problem and its history each time. The recurring cost across these forms of fragmentation went beyond simply switching applications. It was rebuilding enough context---what a study was trying to establish, what had already been decided, how local systems worked, and where the current artifact fit within the wider project---for either a person or an agent to proceed.

\subsubsection{Question loops and specifications stabilized evolving intent}

Having seen early AI use reproduce this fragmentation of scientific intent, the team made a deliberate design choice. The technical lead (P1) proposed borrowing \emph{spec-driven development} from agentic software engineering, in which a written specification guides agent-assisted implementation and, in its stronger forms, is kept in sync with the evolving code~\cite{boeckeler2025sdd,agarwal2026spec}. The team adapted this practice to scientific work, building its workflow around \emph{specifications}: living, study-specific documents that recorded the research question, study design, analytical decisions, expected findings, and criteria for evaluating the work. P1 framed the specification as serving people and agents alike:

\iquote{``Having a single document\ldots{} is useful to force us [into] the asking of those questions\ldots{} But, more importantly, it's also something that we can involve agents with, so in the same way that the spec serves as the interface between me as a developer and the agent that's helping me write the code, this will serve\ldots{} as a shared context for us, the humans, and the agents.''}\pid{P1, technical lead}

Specifications thus resembled research protocols and preregistrations, including emerging plans written for or by research agents~\cite{shin2026auditable,wehr2026closing}, in recording prospective scientific intent, but operated more broadly as living, agent-readable coordination artifacts shared across the team.

Specifications were not static requirements written before agent use. Instead, they were developed through what the team called a \emph{question loop}: a structured sequence in which the agent asked successive questions to elicit and refine the study's assumptions, terminology, objectives, and analytical decisions. The answers were then consolidated into a written specification. Question loops and specifications thus performed complementary work. The loop helped the team articulate intent that was initially tacit or underspecified, while the specification made that intent durable and actionable beyond the immediate conversation. Scientists often began AI-assisted workflows by loading a specification, and progressing or revising it via a question loop. 

\iquote{``The more that you're able to spec a project out, it [acts] as a seed crystal that you can then send an agent to and have a very good shared understanding.''}\pid{P1, technical lead}

The `seed crystal' metaphor captures the specification's deliberately incomplete but generative character, providing enough structure to orient subsequent planning and analysis while remaining open to revision as the study progressed. The complementary value of specifications and question loops was noted by scientists during analysis:

\iquote{``[These AI-suggested analyses are] a really great reflection of having done a really thorough question loop for the spec initially.''}\pid{P3, domain scientist}

At the same time, specifications preserved only what participants and agents made explicit and wrote back into them. In one working session, analytical decisions that P2 had made with an agent remained only in a chat session, prompting P1 to remind the team that \iquote{``this is the whole point that we're keeping a spec, is that we're not left with like [disparate] little conversations.''} Their role in exposing disagreement and their limits as safeguards against incomplete methodological reasoning are developed further down.

\subsubsection{A shared context repository made local knowledge actionable}

Where specifications externalized the intent of a particular study, the team assembled a \emph{shared context repository} that made knowledge accessible across studies. This included terminology, device descriptions, data formats, prior project materials, and instructions for internal tools that agents could access. It brought together material previously distributed across PowerPoints, notes, code, and individual memory. This information was especially important because general-purpose models often misunderstood the capabilities of the team's specialized hardware systems. Without local grounding, an answer could be theoretically plausible while remaining technically incompatible with the device or data. One domain scientist (P3) described the context repository as background material that oriented agents to the team's local world:

\iquote{``[Shared context repository] has been incredible for providing sort of like the bookshelf or the background information to steer the agent to, oh, this is what a [custom device] does, this is the format of the data that it collects, this is how you should read it.''}\pid{P3, domain scientist}

This repository reduced cold starts. Participants could make locally specific requests without explaining the same devices, formats, and tools in every session, and the agent could connect a current question to material elsewhere in the repository. The repository also supported \iquote{``cross-pollination''} of projects, as noted by the team. For example, during a question loop, the agent surfaced a possible analogy in analytical reasoning across two separate studies that was not previously considered by the technical lead (P1).

The evidence nevertheless suggests a bounded form of integration. The repository made local knowledge more available and actionable to agents, but did not by itself ensure that people attended to the same information or remained aware of one another's work (see \S\ref{sec:finding-access-not-awareness} below).

\subsubsection{File-based agent workspaces connected analysis, interpretation, literature, and writing}

Specifications and the context repository became more consequential because agents could use them in the environments where scientific artifacts were being produced. Although interface preferences differed across participants (e.g., VS Code vs. solely command-line interfaces), enabling agents to operate directly on persistent project files was a consistent underlying capability of people's workflows. Earlier interactions had required participants to move material among chat tools, Word documents, notebooks, and other applications. Now, agents could instead directly read and update the artifacts through which the work developed.

This end-to-end integration was clearest in P3's workflow. By the last interview, they were developing a complete manuscript within VS Code. For each result, they asked the agent to summarize analyses, verified the interpretation, and integrated it into the main text. They also used an initial literature review as a corpus and directed the agent through a literature database tool to locate related work. This continuity lowered the threshold for beginning a manuscript:

\iquote{``My activation energy for just paper writing in general is quite high\ldots{} this lowers that\ldots{} barrier\ldots{} Because what you get out of it is\ldots{} at least a skeleton.''}\pid{P3, domain scientist}

This workflow reduced the distance between analysis and writing, and moved practice closer to P1's aspiration that papers become a mere byproduct of answering scientific questions. Yet this integration remained partial: agents could describe individual results and assemble relevant materials, but participants still had to turn these outputs into a coherent scientific account grounded in their domain expertise.

Taken together, specifications, the shared context repository, and an integrated file-based environment formed an infrastructure for carrying scientific context forward. It reduced missing project context, unclear intent, fragmented records, and repeated cold starts, while making assumptions and decisions more inspectable. The following sections examine how this foundation reshaped the team's work: by changing who could undertake computational work, it created new verification demands (\S\ref{sec:findings_verification}); by making human-AI interaction more continuous, it created new attention demands (\S\ref{sec:findings_attention}); and by giving the team shared artifacts to converge around, it supported moments of alignment without resolving its collaborative demands (\S\ref{sec:findings_collaboration}).

\subsection{Capability Augmentation Created Verification Demands}
\label{sec:findings_verification}
The infrastructure described above widened who could perform computational work and how much experienced practitioners could attempt. Domain scientists used agents to initiate, explore, and shape analyses that had previously depended on computational specialists, while the computational scientist redirected effort from implementation toward testing and comparison. These gains, however, moved participants into work they could execute without necessarily being able to evaluate every layer of it. Verification therefore became a distributed and expertise-dependent repertoire rather than a single check performed at the end.

\subsubsection{Domain scientists moved from requesting analyses to driving them}

Before agent adoption, domain scientists could formulate domain-specific questions and judge their relevance, but translating those questions into code often required another person. The technical lead (P1) described specialist availability as a bottleneck: if the relevant person was unavailable or slow to respond, the analysis could not readily progress. This constraint was particularly consequential because the team's data were large, multimodal, and encoded in non-standard formats that could not be explored through familiar spreadsheet operations alone.

Agents changed this division of labor. Domain scientists could formulate a question, generate a notebook, inspect results, and revise the analysis through dialogue with AI rather than handing the question off to a colleague for implementation. P3 emphasized both the extent of this shift and the boundary it crossed:

\iquote{``That's been revolutionary, honestly, for me, is to, as a non-Python coder, to have a tool that does all of that coding very concisely, very quickly.''}\pid{P3, domain scientist}

By the later interview, P3 had used agents to join disparate datasets, conduct statistical analyses, and construct a data pipeline and monitoring dashboard. Domain scientists' contribution shifted toward framing questions, judging domain relevance, and redirecting the analysis as results emerged. For example, in response to an AI-suggested analysis, one domain scientist (P2) pushed back:

\iquote{``A [domain scientist] will look at this experiment\ldots{} [and] there's already an expectation of a lot of [the domain-specific target]\ldots{} but if we can show that there are other things out there\ldots{} then that will be much more powerful.''}\pid{P2, domain scientist}

This was more than faster implementation: it allowed a domain expert to remain directly involved in the computational path through which a scientific question was investigated. This was supported by low-stakes conversational exploration in which domain scientists could develop incomplete ideas and ask basic analytical questions without managing how their uncertainty appeared to a colleague. As P2 put it:

\iquote{``It's its own like statistician like in my pocket that\ldots{} I can be super vulnerable with.''}\pid{P2, domain scientist}

Through these exchanges---question loops surfacing candidate methods, model explanations, and literature lookups---participants broadened their sense of available analytical approaches and accumulated procedural fluency within ongoing work.

\subsubsection{The computational scientist's work shifted to comparison and evaluation}\label{sec:finding-comp-scientist}

The computational scientist (P4) described a different trajectory. P4 mostly worked on separate projects, such as methods development and research tooling, outside the team's shared context repository, and engaged with the domain scientists' analyses mainly as a reviewer. Agents did not primarily enable analyses that P4 was otherwise unable to implement. Instead, they made it practical to generate and compare more implementations, allowing P4 to devote a larger share of their effort to constructing tests and evaluating results:

\iquote{``From 90\% implementation and 10\% testing, it's inverted now that it's, I do 90\% testing and then the 10\% is the actual coding.''}\pid{P4, computational scientist}

This inversion was deliberate, enabling P4 to develop stronger ways to test what agents produced, such as round-trip tests for data transformations, simulations, comparisons across programming languages, and independent replication. Agentic work therefore did not remove expert labor. It redirected that labor toward evaluative activities that were less visible in the final output but central to establishing its validity.

AI augmentation was thus moderated by existing expertise. For domain scientists, agents widened the range of computational work they could execute. For the computational scientist, they widened the range of approaches that could be tested and compared. Implementation became cheaper in both cases, but participants differed substantially in the evaluative resources they could bring to the resulting work, a point we return to below.

\subsubsection{Plausible outputs encouraged deference at expertise boundaries}

Participants scrutinized agent outputs most effectively within domains they understood. Domain scientists could challenge domain-specific claims, notice implausible patterns, or question terminology grounded in domain practice. Their basis for challenge narrowed when an interaction moved into unfamiliar statistical methods, generated code, or an agent's explanation of analysis results. Agents could propose legitimate methods for the wrong question, produce polished figures, and construct persuasive explanations around erroneous results. These risks moved beyond mere fabrication or obviously broken code. 

Two episodes illustrate different qualities to this deference. In one early example, before the team adopted specifications, P2 spent several weeks conducting exploratory data analysis with an agent that successively proposed analytical choices and generated metrics. Without a stable research question or a clear basis for evaluating each suggestion, the scientist accepted the offered path, recalling how the agent's flattering responses drew them in:

\iquote{``I fell into the trap of like, `you're so smart, this is so interesting'\ldots{} And I just kind of kept saying like, `yes, yes, yes,' kind of thing.''}\pid{P2, domain scientist}

Colleagues later questioned the results, which the scientist struggled to explain, and the exploration was set aside. Here, deference developed through an absorbing sequence of plausible suggestions, reinforced by AI's sycophantic interactional style, and the absence of independent evaluative resources to verify suggestions. It was addressed through collaborative scrutiny within the team.  

A later episode involved P3 and a more structured workflow. While conducting data analysis, they followed the agent's recommendation of a particular statistical test, which was valid for other purposes, but it did not answer the research question. Here, the earlier specification kept the research aim visible, and the scientist recognized that they were allowing the interaction to proceed partly to see where it would lead. In retrospect, however, they felt that they had allowed the exploration to proceed without sufficient scrutiny, akin to the earlier example, \iquote{``doing that yes, yes, yes, yes, yes scenario''}. In this case, observed discrepancies with P4's independent analysis prompted them to ultimately challenge the approach.

The two episodes occurred under different research and interaction conditions, yet both exhibited a pattern of repeated acceptance that was only mitigated by the collaborative context. Structured context and independent human work made the later example more inspectable and verifiable, but did not supply the statistical judgment needed to evaluate every recommendation. Scientists also worried that relying on independent human work was a brittle strategy that partially negated the benefit of AI:

\iquote{``In future instances [without an independent human analysis] we may not be able to know if it is, you know, right or not.''}\pid{P2, domain scientist}

Notably, agents' explanations of their outputs in these contexts not only failed to provide independent verification, but could also create a false sense of understanding by providing rationalizations of incorrect results. P4 described a similar failure:

\iquote{``It did an analysis. It found a result that was erroneous, and then it made up an explanation around that and did not critique it.''}\pid{P4, computational scientist}

\subsubsection{Verification became a distributed, expertise-dependent repertoire}

Breakdowns changed how participants approached subsequent work. For P3, for example, the deference episode did not cause them to abandon AI assistance, but recalibrated their trust: \iquote{``everything became sort of suspect''}. P3 developed a layered set of checks, including comparing analyses to specifications to confirm that the research question was still being addressed; checking unfamiliar metrics against the literature; using cross-model critique and comparison; manually verifying basic statistics against source data; and evaluating domain-specific plausibility when results did not look right. These checks covered different failure modes, but none was decisive. For example, model agreement could reproduce shared assumptions, literature could establish that a metric was legitimate without showing that it fit the present question, and spot checks could miss a flawed inferential design.

P4's verification repertoire operated at a different technical level. As noted in \S\ref{sec:finding-comp-scientist} above, they used more formal verification approaches and independent replication, approaching agents as capable but unreliable collaborators:

\iquote{``I am treating the agent as a smart but very disobedient intern. And I question everything that it does.''}\pid{P4, computational scientist}

P4 also asked agents to maintain lab books that recorded intermediate decisions, tests, and corrections. These artifacts made more of the process available for later inspection, although P4 still identified a gap between exhaustive transcripts and a concise audit trail that a human could realistically review.

P4's independent work also provided a check on colleagues' analyses. Beyond surfacing discrepancies like the one above, P4's own statistical analyses, run without AI, served as a benchmark: where P3's agent-assisted results reached \iquote{``essentially the same conclusions''}, it gave P3 confidence in the approach. When reviewing colleagues' agent-assisted analyses, P4 described trying to \iquote{``replicate an analysis to see whether I can [get] the same results''}, sometimes using AI to speed up the setup.

Verification was therefore distributed across people, artifacts, models, literature, source data, and executable tests. The strategies available to each participant depended on what they could independently understand and reproduce. Domain expertise supported plausibility checks and interpretation; computational expertise enabled stronger tests of implementation and method; specifications and lab books preserved intent and process; and independently produced analyses supplied external benchmarks. The strongest checks often depended on another person using a sufficiently independent approach. As later sections show, this made verification reliant on the collaborative connections that increasingly individualized agent workflows did not automatically sustain (see \S\ref{sec:finding-access-not-awareness}--\ref{sec:findings-cross-disciplinary-handoffs}). 

\subsection{Low-Friction Interaction Created Attention Demands}
\label{sec:findings_attention}

Low-friction agent interaction created demands for tracking branching and parallel work, comprehending outputs, and scrutinizing successive choices and their cumulative consequences. Participants managed these demands by externalizing state and adapting both individual exchanges and broader reviews.

\subsubsection{Branching and parallel work required keeping track of context}

The ease of asking another question could interrupt attention to a previous question's answer. One domain scientist (P3) described beginning to read a response, encountering a suggestion that sparked another idea, and following that idea before finishing the original response:

\iquote{``If I jump too fast, I'll miss out on important context that\ldots{} the agent's providing back, so I do need\ldots{} to slow down my thinking a little bit.''}\pid{P3, domain scientist}

P3 kept these branches within one conversation, using its chronological order to find earlier material and a task-oriented checklist to guide their review. Conversational flexibility therefore did not eliminate sequencing work, and instead made transitions easy enough that they had to deliberately slow down to absorb information.

Parallel work could also proceed through multiple agent sessions, which introduced a related problem of directing attention to the right session. For example, the computational scientist (P4), who reported running about six simultaneous sessions, found themselves occasionally entering a prompt into the wrong window. 

This attention management was also exacerbated by the waiting periods inherent in agent interactions, which required participants to decide between staying engaged with the current session or switching to another task. The technical lead (P1) described this tension, noting: \iquote{``My brain, if I switch for too long\ldots{} My context gets polluted.''} This tension was not universal, however, as P3 found responses fast enough that they could wait without becoming distracted. 

\subsubsection{Output required readability before being evaluated}

Taking in agent output was distinct from judging its scientific validity. In one working session, the agent adopted the specification's technical language, prompting P3 to request \iquote{``more\ldots{} plain language''} and P1 to ask for concrete examples. Such requests addressed the effort needed to understand what was being proposed before deciding whether it was appropriate. P3 also distinguished final answers from rapidly streamed intermediate reasoning summaries: they followed parts of the latter, but did not claim to comprehend everything displayed.

The problem was not simply excessive length. Appropriate output depended on its purpose. For example, P4 found generated README files too expansive, while literature reviews and manuscript drafts could be insufficiently thorough. Difficulty taking in an answer could also compound the verification demands described in \S\ref{sec:findings_verification}.

\subsubsection{Successive choices required scrutiny and whole-plan review}

Multiple-choice questions are a common interaction pattern with conversational agents \cite{anthropicAskUserQuestion}. In the team's question loops, this format required attention both to how individual questions framed the alternatives and to how rapid successive decisions shaped the overall plan. 

When faced with multiple-choice questions, participants could pause the sequence, request explanations, or challenge the alternatives. When offered numerical thresholds, for example, P1 asked whether there was a principled way to determine a value rather than simply choosing one. However, without sufficient attention, this format could also enable deference to the agent---as noted by one participant, \iquote{``we're kind of just taking recommendations now''}---or a deferral of decision-making altogether: 

\iquote{``we're having the tendency to choose both [options].''}\pid{P2, domain scientist}

Successive choices also required attention to the output they collectively produced. When developing the analysis specification, for example, participants noticed that they were \iquote{``stacking a whole bunch of analytical approaches''}. 

\subsubsection{Externalizing state and adapting interaction for managing attention}

Participants managed attention partly by moving the state of ongoing work out of memory and into persistent artifacts. P4 asked agents to maintain a working document as they proceeded:

\iquote{``I get the agent to write out a working document of everything that it's doing and fleshing that out as it goes along\ldots{} I don't feel like I have to be constantly aware of something\ldots{} I can happily just double control C and come back to it at another point.''}\pid{P4, computational scientist}

P3 used agents to develop a data-transfer pipeline on a separate machine, together with a dashboard \iquote{``so I could see the progress without having to do queries''}. Although they still checked on the process regularly, the dashboard made its status available without repeated conversational requests. 

Participants also adapted the conversation itself to regulate information intake. P3 found focused and directed (rather than open) questions to lead to responses that were \iquote{``very crisp''}. In working sessions, the team also requested plainer language and concrete examples---\iquote{``it helps me to think through an example''}, as P1 explained.

The team also changed the scale of the conversation to take stock after successive decisions. When analytical approaches accumulated, they requested a review of the whole plan for consistency and opportunities to simplify. This pause complemented scrutiny of individual questions by allowing participants to reconsider the combined consequences of the stepwise exchange. In collaborative working sessions, where developing an agreed specification was the aim, the team often revisited the broader study plan after a few local decisions with the agent (roughly every 2--5 decisions in observed sessions). Later solo sessions included longer stretches: in two examples, researchers made 6--14 local decisions before explicitly returning to the study aims.

Together, these approaches helped individuals manage orientation and comprehension. Keeping multiple people oriented to the same evolving work remained a different problem, examined next.

\subsection{Collaborative Agent Sessions Aligned the Team, but Coordination Remained Human Work}
\label{sec:findings_collaboration}

Working as a team together with agents helped participants surface disagreements and align on terms and direction. Sustaining collaboration was less straightforward. Synchronous collaborative sessions relied on single-user interfaces, and outside them, the shared context repository gave colleagues access to the work but not awareness of it. When work crossed disciplines, scientists orchestrated the handoffs themselves.

\subsubsection{Collaborative question loops surfaced differences and built shared understanding}

The agent-led question loops gave participants a concrete occasion to compare interpretations that might otherwise have remained implicit. Recalling an early trial, the technical lead (P1) described team members favoring different answers to the same question. P1 saw this as a reason to run question loops together rather than individually: the agent was \iquote{``revealing a discrepancy in our thoughts''}. In one working session, the agent identified inconsistent use of three concepts in the analysis specification. Participants discussed the distinctions, challenged wording, and consulted a data schema through the agent. The exchange clarified both terminology and the process that the proposed metrics would measure. One domain scientist (P2) anticipated that this would provide \iquote{``a common language''}.

The resulting specification captured more than decisions made by an individual with an agent. Participants described a shared understanding of the study's questions and direction:

\iquote{``By doing this together through this question loop, we all come out with a better understanding of what this paper is about.''}\pid{P1, technical lead}

These collaborative sessions supported alignment through discussion, rather than merely distributing the same document. Such alignment did not establish scientific correctness, but made assumptions and differences more visible to the people involved. These collaborative agent sessions were difficult to sustain, however, and by the follow-up interviews, work had become predominantly individual. This was described as an intentional move to let the domain scientists proceed with their analyses. Existing agent interfaces also did not easily support such synchronous collaboration, as described below. 

\subsubsection{Single-user interfaces constrained synchronous collaboration}

These gains in shared understanding arose through discussion, yet interaction with the agent remained organized around one person's interface. In working sessions, participants contributed verbally while one person entered prompts and controlled the shared view. P1 sometimes composed text in the meeting chat for domain scientists to copy into the agent conversation. Others requested scrolling to inspect earlier material. Contributing to the discussion therefore did not provide direct control over what the agent received or what was visible.

\iquote{``I wish we had a shared\ldots{} chat\ldots{} so we can all add. This works okay. This is one person's, but our tools could be better.''}\pid{P1, technical lead}

One implication is that the agent received only what was typed. Discussions around its questions were often rich in context, but had to be condensed into a prompt. In one session, the team spent several minutes weighing how to define a key measure, drawing on earlier study decisions, a worked example, and what readers would want to know. Once they agreed, P3 entered a single note, which P1 judged \iquote{``enough context.''} The reasoning behind the group's choice remained in the conversation rather than reaching the agent.

The sessions demonstrated that productive collective work was possible, but depended on participants coordinating contributions, navigation, and pacing around an interface designed for individual interaction.

\subsubsection{Shared context offered access, not awareness}\label{sec:finding-access-not-awareness}

Outside these collaborative sessions, the team coordinated mainly through stand-ups, staff meetings, and messaging, and misalignments could go unnoticed until work was well underway. In an early interview, P2 recalled preparing a polished proposal when P1 had wanted something brief. P3 described the team as \iquote{``somewhat siloed''} and hoped the shared context repository would help in two distinct ways. The first was on-demand access: rather than being briefed, colleagues \iquote{``will already have that context to be able to\ldots{} quickly dig into something if there's a question that arises.''} The second was awareness: helping the team \iquote{``identify more quickly where we need to pull each other in''}. Access made engagement easier once someone initiated it. Awareness required knowing that engagement was needed at all.

By the follow-up interviews, there was no evidence that shared context supported team awareness. Progress was still shared through separately prepared updates, such as a status deck and circulated manuscript drafts. Although colleagues could access the repository, P3 did not believe they used it to follow changes:

\iquote{``People aren't like checking into the repo to see\ldots{} what was the last update or anything like that, as far as I know.''}\pid{P3, domain scientist}

The computational scientist (P4) likewise described handoffs as unchanged: \iquote{``I've stuck something on SharePoint or in OneDrive and that's been the way that those handoffs work.''}

Shared context thus served agents and people differently. It helped agents draw on accumulated project knowledge, but availability alone did not tell colleagues what had changed, why a decision had been made, or where their expertise was needed. Engagement remained dependent on deliberate initiative, as the cross-disciplinary handoffs below illustrate.

\subsubsection{Cross-disciplinary handoffs depended on human orchestration}\label{sec:findings-cross-disciplinary-handoffs}

When colleagues from other disciplines were brought in, the exchange ran through the scientists initiating it rather than through the shared context repository. Agents helped participants prepare and interpret these handoffs, but the scientists did most of the orchestration, as illustrated in the two examples below.

In one example, P2 needed validation evidence for their study from a colleague with specialist expertise. The scientist used the agent to check whether the specialist's replies covered what the study required, draft follow-up requests, and learn the concepts involved. Before sending the first request, they asked the agent to explain its purpose: \pquote{``I should be able to explain to [the specialist] on why I need this information.''} Later requests returned to the same need: \pquote{``What is the ask in simple terms?''}

The scientist also acted as a manual relay between their emails with the specialist and their agent, re-orienting the agent each time the exchange resumed: \pquote{``I have some new information from [the specialist]. Remind me what you need?''} One reply appeared to include a derivation from the specialist's own AI conversation, which the scientist passed to their agent to interpret. The handoff thus connected two people and their separate AI tools only through the scientist copying text between them.

Translation also depended on the scientist's own knowledge. At one point, they corrected the agent's framing with additional context, which changed what validation evidence was needed. They also used the agent to reduce their reliance on the specialist, asking: \pquote{``What can I ask [the specialist], so I can complete the tasks myself or with your help?''}

In another example, P3 used the agent to translate an analysis for a presentation to the wider team. P3 first asked the agent to recover why an analytical decision had been made, then asked that the rationale be conveyed \pquote{``in simple, easy to understand terms to explain to a non-technical audience (non-[discipline experts])''}.

In both cases, AI made cross-disciplinary communication more feasible by explaining unfamiliar concepts, drafting requests, recovering rationale, and producing material suited to the audience. Yet it acted only within one scientist's conversation. The scientist had to recognize what a colleague needed, request translations piece by piece, relay messages between people and agents, and assemble the results. P4 described the broader capability as still missing:

\iquote{``How can AI not just accelerate within a group, but also be able to do that knowledge transfer that means that the different groups can be more responsive to the needs of another\ldots{} that's not just getting the AIs to talk to one another, but also having the AIs sort of bridge the language and the jargon.''}\pid{P4, computational scientist}

%% file: 5-discussion.tex
\section{Discussion}

Across planning, analysis, interpretation, and writing, agentic infrastructure reconfigured rather than automated away human scientific work---broadening execution while reshaping demands on verification, attention, and coordination. Below, we synthesize what this reconfiguration implies for human--AI scientific practice, outline design directions for making agent-assisted work \emph{valid}, \emph{manageable}, and \emph{collaborative}, and consider the scope and limitations of our study.

\subsection{From Individual Capability to Collective Scientific Work}

Recent large-scale adoption reports of AI for science show workflow-integrated agents easing execution while shifting bottlenecks downstream toward validation, auditing overhead, and team reorganization~\cite{codreanu2026science,hermle2026discovery}, building on earlier accounts of generative AI's promise and institutional risks~\cite{wagman2025science}. Our case study illuminates the local mechanisms behind these macro-level shifts: while living specifications, shared context, and file-based workspaces reduced fragmentation across stages, they surfaced three interdependent tensions.

First, expanding individual capability highlighted the distinction between \emph{implementation independence} and \emph{evaluative independence}. Agentic workflows widened what domain scientists could run and allowed the computational scientist to redirect effort toward testing (\S\ref{sec:finding-comp-scientist}). Yet executing an analysis remained distinct from judging its methodological validity. Echoing survey evidence that less experienced programmers may equate productivity with generation speed rather than validation~\cite{obrien2026survey}, and fieldwork showing how numerically plausible outputs can conceal invalid procedures~\cite{passi2026oversight}, even specification-grounded workflows permitted deference when an agent recommended inappropriate methods and rationalized errors. As prior work underscores, closed human--AI loops and circular model explanations cannot substitute for independent evidence~\cite{obrien2025scientists,obrien2026validation}.

Second, lower-friction execution did not guarantee \emph{sustained orientation}. Consistent with B{\"a}uerle et al.'s account of intertwined \emph{intentmaking} and \emph{sensemaking}---and the accompanying risk of specification drift as exploration becomes cheap~\cite{bauerle2026intentmaking}---rapid conversational branching, parallel sessions, and incremental choices outpaced unaided attention. Participants stayed oriented only through deliberate state-externalizing work and periodic whole-plan reviews, paralleling emerging ``landmarking'' conventions~\cite{obrien2026landmarks} and highlighting the ongoing effort required to keep evolving work legible across interruptions~\cite{lindley2026coordination}.

Third, shared context and moments of alignment did not automatically yield collective awareness or sustained coordination. While synchronous question loops surfaced disagreements and built shared understanding despite single-user interfaces, a shared repository grounded agents without telling colleagues what had changed, what was verified, or whose expertise was needed (\S\ref{sec:finding-access-not-awareness}), leaving cross-disciplinary handoffs dependent on manual human relay (\S\ref{sec:findings-cross-disciplinary-handoffs})---echoing CSCW accounts of common information spaces and boundary artifacts~\cite{bannon1997constructing,star1989institutional,lee2007boundary}.

Crucially, these three tensions reinforce one another. Attention demands directly affect verification: rapid successive choices, conversational branching, and technical outputs that are hard to parse invited deference, while running parallel sessions for testing and comparison created more context to track. Meanwhile, implementation capabilities shifted analyses into more individualized workflows with fewer built-in handoffs to colleagues, even though catching deference still depended on colleagues' scrutiny or independent analyses (\S\ref{sec:findings_verification}). Individual state-externalizing work such as working documents and checklists kept one person oriented without giving teammates awareness of what had changed or where their expertise was needed (\S\ref{sec:finding-access-not-awareness}). The central design challenge is therefore to address these tensions together, designing agentic workflows that keep expanded scientific work \emph{valid}, \emph{manageable}, and \emph{collaborative}---the three design directions we describe next.

\subsection{Make It Valid}

Because expertise and stakes vary across a team, verification cannot be uniform or exhaustive. Closed human--AI loops fail at expertise boundaries, where fluent rationalizations breed false confidence~\cite{obrien2025scientists,obrien2026validation}, and full transcripts are too dense to audit~\cite{dhanorkar2026oversight}. Workflows must therefore help scientists choose and run independent verification strategies, and judge how much verification is enough.

\subsubsection{Expose a repertoire of independent verification strategies}

Rather than leaving verification ad hoc or hiding it in background checks, interfaces should expose an actionable repertoire of independent strategies~\cite{gu2024analysts}. In science, verification is not just error checking: engaging with checks builds the understanding of data and problem structure needed for iterative inquiry. Depending on task and expertise, these strategies include data and literature cross-checks, falsification probes rather than self-justifying explanations, executable tests and independent replications, and---where a task exceeds a researcher's own expertise---bringing in a specialist colleague via targeted, translated handoffs (\S\ref{sec:disc-handoffs}). Neither model agreement nor fluent self-explanation counts as independent evidence.

\subsubsection{Separate execution, scientific validity, and epistemic status}

To help judge \emph{how much} verification is enough, consequential outputs should include a concise verification record separating execution from scientific justification, flagging unverified assumptions, and labeling \emph{epistemic status}. As the computational scientist (P4) noted, everyday tools lack workflows \iquote{``where you start off being completely wide open and then sort of narrowing down,''} as a \iquote{``hypothesis gets sort of hardened into a claim\ldots{} until you can say it's a fact.''} Distinguishing speculative hypotheses from claims backed by computational checks, specialist review, or empirical validation keeps untested ideas from reading as settled findings amid growing hypothesis backlogs~\cite{codreanu2026science} and scales effort to stakes. Together, these records align with Passi and Singh's call for usable, method-critical oversight~\cite{passi2026oversight} and complement provenance and typed-state systems like Veriscope~\cite{meng2026veriscope} and Mycelium~\cite{choudhury2026networked}: linking claims to code and data shows where a result came from, while verification records with explicit epistemic labels show whether the method was appropriate and how strongly the claim is supported.

\subsection{Make It Manageable}

\subsubsection{Make working state persistent and ambiently legible}

As agentic work spans branches, parallel sessions, and asynchronous runs, chat transcripts fail as an orientation substrate. Scientists' independent turn to agent-maintained working documents, lab books, and status dashboards points to a clearer design principle: treat persistent, human-editable working state as a first-class artifact rather than an ad hoc prompting habit.

A compact state view should surface the active research question, branch, key decisions, verification status, pending checks, and next steps so researchers can recover context across interruptions without replaying transcripts. Lightweight ambient indicators should likewise track long-running jobs without conversational polling or disruptive context switches. This builds on O'Brien's human-readable ``landmarks''~\cite{obrien2026landmarks}, Cocoa's exposed plans and progress~\cite{feng2026cocoa}, and Lindley et al.'s emphasis on tracking representation status across re-entry for \emph{coordination continuity}~\cite{lindley2026coordination}. Interfaces should amplify lightweight living documents rather than imposing heavy orchestration dashboards where simpler artifacts suffice.

\subsubsection{Maintain editable scientific plans with whole-plan checkpoints}

Keeping evolving work manageable requires surfacing not only session state, but the cumulative analytical plan. Because analytical intent unfolds through exploration rather than up front~\cite{drosos2024rubberduck,tankelevitch2024metacognitive,bauerle2026intentmaking}, step-by-step elicitation---such as rapid multiple-choice loops~\cite{anthropicAskUserQuestion}---creates paired manageability and validity risks: researchers lose sight of the overall design, accumulate overlapping or drifting methods, and slip into incremental deference until they pause to simplify.

Workflows should therefore treat analytical commitments as editable scientific plans that foreground consequential choices before execution, including which research question a method answers, its assumptions, and what remains unresolved. Stepwise prompting should pair with periodic \emph{whole-plan checkpoints} that synthesize accumulated choices, flag drift or redundancy against study aims, and invite simplification before continuing. Recent systems address pieces of this space through interleaved co-planning~\cite{kazemitabaar2024steering,feng2026cocoa}, prompt-time rule checking~\cite{feng2026intentlint}, and conflict-aware updates to persistent intent specifications~\cite{vaithilingam2025semantic}.

\subsection{Make It Collaborative}

\subsubsection{Enable synchronous joint intentmaking and sensemaking}

Grounding theory~\cite{clark1991grounding} and evidence that language models presume rather than initiate grounding~\cite{shaikh2024grounding,shaikh2025rifts,poelitz2026benchmark,poelitz2026referential} explain why synchronous question loops proved so productive: collaborators interpreted outputs together, surfaced tacit assumptions, and negotiated shared terminology in real time. Yet current agent interfaces remain single-user, offering little native collaboration support---funneling sessions through one driver and compressing spoken deliberation into terse prompts so team reasoning never reaches the agent's context or specification.

Workspaces should support intertwined \emph{intentmaking} and \emph{sensemaking}~\cite{bauerle2026intentmaking} as synchronous, multi-party activities: independent navigation of AI-generated outputs and artifacts, attributable proposals and disagreement flags, and lightweight capture of spoken or written rationale into living specifications so \emph{why} decisions were made and open trade-offs persist. Combining co-planning and rule-scaffolding tools like Cocoa~\cite{feng2026cocoa} and IntentLint~\cite{feng2026intentlint} with real-time multi-party participation~\cite{lehmann2026collaborative} and rationale-extraction approaches like Aleena~\cite{dani2026aleena} would let shared artifacts reflect collective understanding and intent. Even then, consensus is not correctness; interfaces should preserve dissent rather than casting the agent as a neutral arbiter.

\subsubsection{Turn shared context into proactive asynchronous coordination}\label{sec:disc-handoffs}

Between synchronous exchanges, shared repositories ground agents well, yet CSCW theory explains why passive storage rarely sustains asynchronous collaboration: shared artifacts work as common information spaces through ongoing articulation work~\cite{bannon1997constructing,schmidt1992taking,suchman1987plans}. In our study, shared context informed agents without signaling what changed or whose expertise was needed (\S\ref{sec:finding-access-not-awareness}), leaving asynchronous exchanges---including cross-disciplinary requests---dependent on manual relay across isolated AI threads (\S\ref{sec:findings-cross-disciplinary-handoffs}). Scientists performed this articulation work themselves: recognizing what a colleague needed, requesting translations, relaying messages between people and agents, and assembling the results---work that neither the agents nor the shared repository captured or supported. Awareness, in this sense, is actively produced, not passively absorbed: co-located collaborators talk aloud about what others need to know~\cite{heath1992collaboration}. Shared repositories offered no such equivalent.

Bridging this gap requires turning passive shared context into \emph{proactive coordination support} that sustains \emph{coordination continuity}~\cite{lindley2026coordination,molinaro2026goals} across sessions. Rather than expecting colleagues to poll repositories, workflows should selectively surface consequential changes, open questions, and verification status to relevant teammates. Cross-disciplinary handoffs are a key example: workflows can draft recipient-specific, reviewable briefs---summarizing changes, checks run, why specialist input is needed, and what validation is requested---bridging disciplinary jargon while keeping scientists in control of framing. Candidate mechanisms include Mycelium's active context routing~\cite{choudhury2026networked} and Aleena's ownership and open-question tracking~\cite{dani2026aleena}. Crucially, proactive coordination must respect attention costs and social boundaries---avoiding specialist overload, over-assuming tacit expertise can be codified, or reducing collaboration to unmediated agent-to-agent exchange.

\subsection{Limitations and Scope}

Three aspects of our study bound how these implications should be interpreted. First, we followed four participants from a single interdisciplinary empirical science team inside a large technology organization with bespoke technical scaffolding (custom agent, internal tools, and shared context repository); academic or smaller labs without dedicated engineering support may face steeper infrastructure barriers even when confronting similar verification and coordination tensions. Second, our study is observational rather than experimental: it cannot isolate causal effects of agent adoption (such as changes in siloing or specialist touchpoints) and does not evaluate the design directions proposed here. Third, our analysis draws on qualitative interviews, observed sessions, and human-AI conversation logs with uneven coverage across roles (Table~\ref{tab:participants}), without an independent ground-truth audit of generated analyses. Future work should examine how these dynamics play out across institutional settings and evaluate whether explicit verification checkpoints, persistent working state, and translated handoffs improve rigor and coordination in sustained team practice.

%% file: 6-conclusion.tex
\section{Conclusion}

Our qualitative case study of an interdisciplinary empirical science team shows that workflow-integrated AI agents can reduce fragmentation and broaden who can execute computational analyses, yet they reconfigure rather than automate away human scientific work. Making these gains scientifically durable requires designing beyond faster execution so that agent-assisted work is \emph{valid}, \emph{manageable}, and \emph{collaborative}---supporting independent evaluation at expertise boundaries, sustained orientation across branching work, and human coordination beyond passive shared storage. Ultimately, the promise of agentic infrastructure in science lies not simply in greater analytical throughput, but in work whose evolving intent can be recovered, whose evidence can be independently inspected, and whose unresolved questions can reach---in intelligible terms---the collaborators best positioned to challenge or extend them.